\documentclass[10pt,english,british,tightenlines,eqsecnum,
floats,aps,amsmath,amssymb,nofootinbib,superscriptaddress,prd,showpacs,showkeys]
              {revtex4}
\usepackage[latin9]{inputenc}
\usepackage{color}
\usepackage{babel}
\usepackage{amsmath}
\usepackage{amssymb}
\usepackage{graphicx}
\usepackage{esint}
\usepackage[unicode=true,pdfusetitle,
 bookmarks=true,bookmarksnumbered=false,bookmarksopen=false,
 breaklinks=false,pdfborder={0 0 1},backref=false,colorlinks=false]
 {hyperref}

\makeatletter
\@ifundefined{textcolor}{}
{%
 \definecolor{BLACK}{gray}{0}
 \definecolor{WHITE}{gray}{1}
 \definecolor{RED}{rgb}{1,0,0}
 \definecolor{GREEN}{rgb}{0,1,0}
 \definecolor{BLUE}{rgb}{0,0,1}
 \definecolor{CYAN}{cmyk}{1,0,0,0}
 \definecolor{MAGENTA}{cmyk}{0,1,0,0}
 \definecolor{YELLOW}{cmyk}{0,0,1,0}
}

\usepackage{babel}

\usepackage{euscript}\usepackage{epsfig}

\usepackage{amsfonts}

\usepackage{fancyhdr}

\makeatother

\newcommand{\Lcoh}{L_{\mathrm{coh}}}
\newcommand{\Dmp}{\mathcal{D}}
\newcommand{\Xip}{\Xi}
\newcommand{\Tr}{\mathrm{Tr}}
\newcommand{\Losc}{L_{\mathrm{osc}}}

\begin{document}
\title{Angle-locked R\'enyi entropy plateau in wave-packet\\
decoherence of neutrino oscillations: a population-preserving\\
diagnostic}

\author{N. Razzaghi}
\email{n.razzaghi@iau.ac.ir}

\affiliation{Department of Physics, QA.C., Islamic Azad
University, Qazvin, Iran}

\date{\today}

\begin{abstract}
We compute the R\'enyi entropy $H_{\alpha}$ of the flavor state of
a propagating neutrino after tracing out the unobserved spatial
wave packet. For Gaussian packets the two-flavor reduced density
matrix depends on the baseline only through
$\Xip(L)=[\cos^{2}2\theta+\sin^{2}2\theta\,\Dmp^{2}(L)]^{1/2}$
with $\Dmp(L)=\exp[-(L/\Lcoh)^{2}]$, so that the whole family
$H_{\alpha}(L)$ is available in closed form. In the asymptotic
regime $\Xip\to|\cos2\theta|$ and the entropy saturates at a value
locked to the mixing angle, reaching $\ln2$ only at maximal
mixing. Because $H_{\alpha}$ is a function of the spectrum alone,
the plateau height does not identify the basis in which coherences
are lost; it records whether the mass-basis populations
$|U_{\alpha i}|^{2}$ are preserved. Pure dephasing in any basis
leaves those populations intact and gives the same angle-locked
value, whereas only a channel that also equalizes populations
reaches $\ln2$. In three flavors the curve acquires a two-riser
structure, with an inflection at $u\simeq1.7$ and a second riser
at $u\simeq\Delta m^{2}_{31}/\Delta m^{2}_{21}$, where $u$ is the
baseline in units of the shortest coherence length; the upper
asymptote stays below $\ln3$. We give the short-baseline
expansions of $H_{\alpha}$, correct the coherence-length scales
quoted in prior versions of this analysis, and show that at
realistic packet widths the effect is a solar-neutrino signature.
The entropy is not itself a counting observable: extracting it
requires a tomographic reconstruction of $\rho_f$, so the plateau
height is a diagnostic of the reconstructed state.
\end{abstract}


\maketitle

\section{Introduction}
\label{sec:intro}
Neutrino flavor change is by now a quantitatively established
phenomenon \cite{Pontecorvo1968,Maki1962}, and the plane-wave
description reproduces the observed oscillation probabilities to
good accuracy. A faithful description of production, propagation and
detection as \emph{localized} processes, however, requires the wave
packet (WP) treatment \cite{Kayser1981,GiuntiKim2007,Beuthe2003}.
Because the mass eigenstates have different group velocities, their
envelopes separate over macroscopic baselines; the interference term
of the oscillation probability is damped, and the phenomenon is
referred to as WP decoherence
\cite{Nussinov2000,AkhmedovSmirnov2009,Naumov2010}.

From the point of view of quantum information, the same physics has a
natural reading. Detectors record flavor, not the microscopic
position of the envelope; tracing over the spatial degree of freedom
produces a reduced density matrix $\rho_f$ for the flavor sector
which is generally mixed. Entanglement and entropy of such reduced
states have been studied extensively in the literature
\cite{Blasone2015,Capolupo2019,MitaniOda2023}, mostly with the von
Neumann entropy or with entanglement measures referred to the
\emph{flavor} basis.

In this paper we take a complementary route. We work directly in the
mass basis, where the effect of WP separation is a purely
multiplicative damping of the coherences, and we characterize the
resulting mixed state with the one-parameter family of R\'enyi
entropies \cite{Renyi1961,Zyczkowski2003}
\begin{equation}
H_{\alpha}(\rho)=\frac{1}{1-\alpha}\ln\Tr(\rho^{\alpha}),
\qquad \alpha>0,\ \alpha\neq1 .
\label{eq:def}
\end{equation}
The choice is not cosmetic. Because the two-flavor spectrum is
$\lambda_{\pm}=(1\pm\Xip)/2$ with a single decoherence variable
$\Xip$, the family $H_{\alpha}$ is exactly solvable, and the index
$\alpha$ acts as a tunable spectral filter: $\alpha<1$ weights the
small eigenvalue and is therefore a sensitive early-warning probe of
the onset of separation, while $\alpha>1$ tracks the departure of
the dominant eigenvalue from unity. The case $\alpha=2$ is
particularly convenient because it is a polynomial in the density
matrix elements, $H_{2}=-\ln\Tr(\rho_f^{2})$.

Our main result is qualitative rather than numerical. In the
asymptotic regime the mass-basis plateau is
$H_{\alpha}^{(\infty)}=H_{\alpha}\big(|\cos2\theta|\big)$, i.e.\ it is
\emph{locked to the mixing angle}. It is worth stating at the outset
what this does and does not mean, because the point is easy to get
wrong. The R\'enyi entropy is a function of the spectrum of $\rho_f$
alone and is therefore invariant under a change of basis: it cannot
by itself reveal \emph{which} basis decohered. What the plateau
height measures is the asymptotic \emph{spectrum}, and hence the
asymptotic \emph{populations} of $\rho_f$ in the mass basis, which
are the numbers $|U_{\alpha i}|^{2}$ fixed at production. Any
mechanism that suppresses the coherences while leaving those
populations untouched---in particular pure dephasing in the mass
basis, which is what envelope separation does---produces the same
angle-locked plateau. The value $\ln2$, by contrast, requires the
populations themselves to be equalized, i.e.\ a depolarizing channel
that drives $\rho_f\to\mathbb{1}/2$; pure dephasing in the flavor
basis does \emph{not} do this, since it leaves the initial flavor
populations $(1,0)$ intact and yields $H_{\alpha}=0$. The plateau
height is therefore a discriminator between \emph{preservation} and
\emph{equilibration} of the mass-basis populations, not between two
dephasing bases. We also extend the
construction to three flavors, where the plateau structure becomes a
two-riser curve, and we correct the numerical coherence-length
scales used in prior versions of this analysis.

The paper is organized as follows. Section~\ref{sec:formalism}
recalls the WP formalism and derives $\rho_f$. Section~\ref{sec:renyi}
discusses general properties of $H_{\alpha}$ and the purity relation.
Section~\ref{sec:twoflavor} gives the closed-form two-flavor result
and its limits, Sec.~\ref{sec:threeflavor} the three-flavor
extension, and Sec.~\ref{sec:compare} what the plateau height does and does
not measure. Section~\ref{sec:scales} collects the
numerical scales and Sec.~\ref{sec:previous} places the result in the
context of earlier work. We conclude in Sec.~\ref{sec:conclusions}.
Appendix~\ref{app:rate} gives the entropy production rate and
Appendix~\ref{app:conv} fixes the width conventions.

\section{Wave-packet formalism and the reduced density matrix}
\label{sec:formalism}
A neutrino of flavor $\alpha$ produced at $x=0$ is written as
\begin{equation}
|\nu_{\alpha}\rangle=\sum_i U_{\alpha i}^{*}\,|\nu_i\rangle ,
\end{equation}
with $U$ the PMNS matrix. After propagation each mass eigenstate
carries a spatial envelope $\psi_i(x,t)$,
\begin{equation}
|\nu_{\alpha}(t)\rangle=\sum_i U_{\alpha i}^{*}\,\psi_i(x,t)\,|\nu_i\rangle ,
\end{equation}
normalized as $\int dx\,|\psi_i|^{2}=1$. The full state
$\rho=|\nu_\alpha\rangle\langle\nu_\alpha|$ lives in
flavor$\otimes$space; since the spatial coordinate is not measured,
we integrate it out,
\begin{equation}
\rho_f=\Tr_{\mathrm{sp}}\rho,\qquad
(\rho_f)_{ij}=U_{\alpha i}^{*}U_{\alpha j}\,\mathcal{G}_{ij}(L),
\label{eq:rhof}
\end{equation}
where the overlap integral is
\begin{equation}
\mathcal{G}_{ij}(L)=\!\int\! dx\,\psi_i^{*}(x,L)\,\psi_j(x,L)\,
e^{-i\Delta m_{ij}^{2}L/(2E)} .
\label{eq:overlap}
\end{equation}
For Gaussian envelopes of width $\sigma_x$ (defined precisely in
Appendix~\ref{app:conv}) one obtains
\begin{equation}
G_{ij}(L) = \exp\left(-i\,\frac{\Delta m_{ij}^{2}L}{2E}\right)
\exp\left(-\left(\frac{L}{L_{\mathrm{coh}}^{ij}}\right)^{2}\right)
\exp\left(-2\pi^{2}\left(\frac{\sigma_x}{L_{\mathrm{osc}}^{ij}}\right)^{2}\right),
\label{eq:Gaussian}
\end{equation}

with the oscillation length $\Losc^{ij}=4\pi E/\Delta m_{ij}^{2}$
and the coherence length
\begin{equation}
\Lcoh^{ij}=\frac{4\sqrt{2}\,E^{2}\sigma_x}{|\Delta m_{ij}^{2}|}.
\label{eq:Lcoh}
\end{equation}
The second factor in Eq.~\eqref{eq:Gaussian} is the group-velocity
separation of the envelopes; the third is the kinematic
(localization) factor required by energy--momentum conservation at
production and detection. For the widths relevant to accelerator and
reactor experiments the third factor differs from unity by at most
$5\times10^{-6}$ (Appendix~\ref{app:conv}), so that the whole
decoherence is carried by $\Dmp(L)\equiv\exp[-(L/\Lcoh)^{2}]$. We stress that
Eq.~\eqref{eq:Lcoh} is a \emph{convention-dependent} statement: the
numerical prefactor changes with the definition of $\sigma_x$, and
Eq.~\eqref{eq:Lcoh} corresponds to the rms convention
$\sigma_x=\sigma_{\rm rms}/(2\sqrt2)$ used in
Ref.~\cite{GiuntiKim2007}; see Appendix~\ref{app:conv} for the
translation to other conventions. This point is the origin of the
numerical discrepancy corrected in Sec.~\ref{sec:scales}.

Because the phase in Eq.~\eqref{eq:Gaussian} is a pure phase, the
eigenvalues of $\rho_f$ depend only on the moduli of the coherences.
This is the structural reason why the entropies below are insensitive
to the fast oscillation and probe only the irreversible envelope
separation.

\section{R\'enyi entropy of the reduced state}
\label{sec:renyi}
For a density operator with spectrum $\{\lambda_k\}$,
Eq.~\eqref{eq:def} reads
\begin{equation}
H_{\alpha}=\frac{1}{1-\alpha}\ln\Big(\sum_k\lambda_k^{\alpha}\Big),
\qquad \lambda_k\ge0,\quad \sum_k\lambda_k=1 .
\end{equation}
The index $\alpha$ is a spectral weighting exponent: $\alpha>1$
enhances the largest eigenvalue, $0<\alpha<1$ the smallest. The
familiar limits are
\begin{align}
\lim_{\alpha\to1}H_{\alpha}&=-\Tr(\rho\ln\rho)\equiv S_{\rm vN},\\
\lim_{\alpha\to0^{+}}H_{\alpha}&=\ln\,\mathrm{rank}(\rho),\\
\lim_{\alpha\to\infty}H_{\alpha}&=-\ln\lambda_{\max}.
\end{align}
For a two-level system with spectrum $\lambda_\pm=(1\pm\Xip)/2$ the
whole family collapses onto a single function of $\Xip$,
\begin{equation}
H_{\alpha}(\Xip)=\frac{1}{1-\alpha}
\ln\!\Big[\Big(\frac{1+\Xip}{2}\Big)^{\alpha}
+\Big(\frac{1-\Xip}{2}\Big)^{\alpha}\Big],
\label{eq:Halpha}
\end{equation}
which is monotonically decreasing in $\Xip$ for every $\alpha>0$
(Appendix~\ref{app:rate}), so that entropy growth is equivalent to
the shrinking of $\Xip$. Two properties of Eq.~\eqref{eq:Halpha} are
worth recording. First, $H_{\alpha}$ is monotonically decreasing in
$\alpha$ at fixed $\Xip$; the ordering $H_{0.5}>H_{1}>H_{2}>H_{\infty}$
is a mathematical property of the R\'enyi family and carries no
dynamical information by itself. Second, the \emph{shape} in $L$ does
depend on $\alpha$, and this is where the diagnostic power lies
(Sec.~\ref{sec:twoflavor}).
\subsection{Purity and the case $\alpha=2$}
For $\alpha=2$,
\begin{equation}
H_{2}=-\ln\Tr(\rho_f^{2})=-\ln\mathcal{P},
\qquad
\mathcal{P}=p_1^{2}+p_2^{2}+2|c|^{2},
\label{eq:purity}
\end{equation}
where $p_i$ are the mass-basis populations and $c$ the coherence.
Using $p_1p_2=\tfrac14\sin^{2}2\theta$ and $|c|^{2}=p_1p_2\Dmp^{2}$
one obtains the exact identity
\begin{equation}
1-\mathcal{P}=\tfrac12\sin^{2}2\theta\,\big(1-\Dmp^{2}\big),
\label{eq:purityloss}
\end{equation}
i.e.\ the purity deficit is directly proportional to the loss of
envelope overlap. Equivalently
\begin{equation}
H_{2}(L)=-\ln\!\Big[\frac{1+\Xip^{2}(L)}{2}\Big].
\label{eq:H2}
\end{equation}
Equation~\eqref{eq:H2} is algebraically simple, but we emphasize what
it does and does not buy. It removes the operator logarithm, not the
need for the coherences: $\mathcal{P}$ still requires the off-diagonal
elements of $\rho_f$, i.e.\ flavor-basis populations in at least two
incompatible bases, and hence a tomographic reconstruction. What
Eq.~\eqref{eq:purityloss} does provide is a statement that is
insensitive to an overall normalization of the event rates, since
$\mathcal{P}$ is a homogeneous function of degree zero in the
elements of $\rho_f$ once they are expressed as fractions of the total
rate; it is not insensitive to the relative normalization of the two
flavor channels, which must still be controlled.

\section{Two-flavor closed form and its limits}
\label{sec:twoflavor}
For the state $|\nu_\alpha\rangle=\cos\theta|\nu_1\rangle+
\sin\theta|\nu_2\rangle$ the reduced matrix in the mass basis is
\begin{equation}
\rho_f(L)=
\begin{pmatrix}
\cos^{2}\theta & \tfrac12\sin2\theta\,\Dmp(L)e^{-i\Phi(L)}\\[2pt]
\tfrac12\sin2\theta\,\Dmp(L)e^{i\Phi(L)} & \sin^{2}\theta
\end{pmatrix},
\label{eq:rho2}
\end{equation}
with $\Phi=\Delta m^{2}L/(2E)$. Its spectrum is
\begin{equation}
\lambda_{\pm}(L)=\frac{1\pm\Xip(L)}{2},
\label{eq:Xi}
\end{equation}
with
\begin{equation}
\Xip(L)=\sqrt{\cos^{2}2\theta+\sin^{2}2\theta\,\Dmp^{2}(L)} .
\label{eq:Xidef}
\end{equation}
Inserting Eq.~\eqref{eq:Xi} into Eq.~\eqref{eq:Halpha} gives the exact
closed form
\begin{equation}
\boxed{\;
H_{\alpha}(L)=\frac{1}{1-\alpha}\ln\!\Big[
\Big(\frac{1+\Xip(L)}{2}\Big)^{\alpha}
+\Big(\frac{1-\Xip(L)}{2}\Big)^{\alpha}\Big]\;}
\label{eq:main}
\end{equation}
which is the central formula of this paper. Three regimes follow
immediately.

\emph{(i) Coherent limit.} For $L\ll\Lcoh$, $\Dmp\to1$, $\Xip\to1$,
$\lambda_+\to1$, $\lambda_-\to0$ and $H_{\alpha}\to0$ for all
$\alpha$: the state is pure.

\begin{figure}[t]
\centering
\includegraphics[width=11cm]{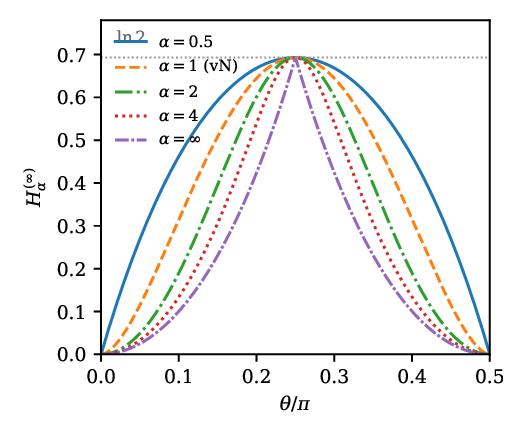}
\caption{Asymptotic plateau $H_{\alpha}^{(\infty)}$ of
Eq.~\eqref{eq:plateau} versus $\theta/\pi$. The mass-basis plateau
is angle locked: it equals $\ln2$ only at $\theta=\pi/4$ and
decreases monotonically as the mixing departs from maximal. The
dotted line marks $\ln2$.} \label{fig:plateau}
\end{figure}

\emph{(ii) Asymptotic limit.} For $L\gg\Lcoh$, $\Dmp\to0$ and
\begin{equation}
\begin{aligned}
&\Xip\to|\cos2\theta| ,\\
&H_{\alpha}^{(\infty)}=\frac{1}{1-\alpha}\ln\!\Big[
\Big(\frac{1+|\cos2\theta|}{2}\Big)^{\alpha}
+\Big(\frac{1-|\cos2\theta|}{2}\Big)^{\alpha}\Big].
\end{aligned}
\label{eq:plateau}
\end{equation}
The plateau is a function of $\theta$ only. It reaches the maximum
$\ln2$ \emph{only} at maximal mixing $\theta=\pi/4$, where
$|\cos2\theta|=0$; for $\theta=0.30$ ($|\cos2\theta|=0.825$) one finds
$H_{1}^{(\infty)}=0.296$ and $H_{2}^{(\infty)}=0.174$, and for
$\theta=0.10$ the values $0.056$ and $0.020$. This is the
angle-locking announced in the Introduction and displayed in
Fig.~\ref{fig:plateau}. The same figure shows that the ordering of
the curves in $\alpha$ is fixed: $H_{\alpha}^{(\infty)}$ decreases
monotonically with $\alpha$ for every $\theta$, since
$H_{\alpha}$ is decreasing in $\alpha$ at fixed spectrum, and it is
bounded below by the min-entropy
$H_{\infty}^{(\infty)}=-\ln\lambda_{\max}=\ln[2/(1+|\cos2\theta|)]$,
which equals $0.091$ at $\theta=0.30$ and $0.010$ at $\theta=0.10$.
For $\theta=0.30$ the full set is $H_{0.5}=0.448$, $H_{1}=0.296$,
$H_{2}=0.174$, $H_{4}=0.122$ and $H_{\infty}=0.091$, so the total
spread across indices, $H_{0.5}-H_{\infty}=0.356$, is about half
of $\ln2=0.693$, i.e.\ of the same order as the maximal signal, and
the spread between the two
indices most often quoted in the literature,
$H_{0.5}-H_{1}=0.151$, is about one fifth of it. The choice of index
therefore matters quantitatively for the height of the plateau, not
only for the transient.

\emph{(iii) Short-baseline expansion.} Writing $x=L/\Lcoh\ll1$ and
$s\equiv\sin^{2}2\theta$, the expansion of Eq.~\eqref{eq:Xi} to
fourth order---valid for $x\ll1$ with $sx^{2}\ll1$, the latter
being automatic whenever $x\ll1$ since $s\le1$---is
\begin{equation}
\Xip=1-sx^{2}+\Big(s-\frac{s^{2}}{2}\Big)x^{4}+\mathcal{O}(x^{6}),
\label{eq:Xiexp}
\end{equation}
whence
\begin{equation}
\lambda_{-}=\frac{s}{2}x^{2}+\Big(\frac{s^{2}}{4}-\frac{s}{2}\Big)x^{4}
+\mathcal{O}(x^{6}).\label{eq:lmexp}
\end{equation}
Note the negative quartic coefficient: the growth of the small
eigenvalue is \emph{sub}-quadratic in the sense that it bends below
the pure $x^{2}$ law, which is why the entropy rise is slower than a
naive Gaussian estimate would suggest. With
$\varepsilon\equiv\lambda_{-}\simeq(s/2)x^{2}$ one gets, for
$0<\alpha<1$,
\begin{equation}
H_{\alpha}\simeq\frac{\varepsilon^{\alpha}}{1-\alpha}
=\frac{1}{1-\alpha}
\Big[\frac{s}{2}\Big(\frac{L}{\Lcoh}\Big)^{2}\Big]^{\alpha},
\label{eq:sub}
\end{equation}
a sub-linear power law with asymptotic logarithmic slope $d\ln
H_{\alpha}/d\ln\varepsilon=\alpha$. The approach to this power law
is from below and can be made explicit: expanding
Eq.~\eqref{eq:Halpha} for $\varepsilon\ll1$ at fixed $\alpha<1$,

\begin{equation}
H_{\alpha}=\frac{1}{1-\alpha}\Big[\varepsilon^{\alpha}
-\alpha\varepsilon-\tfrac12\varepsilon^{2\alpha}
+\alpha\varepsilon^{1+\alpha} +\tfrac13\varepsilon^{3\alpha}
-\tfrac{\alpha}{2}\varepsilon^{2} -\alpha\varepsilon^{2\alpha+1}
+\mathcal{O}(\varepsilon^{4\alpha},\varepsilon^{3})\Big],
\label{eq:subexp}
\end{equation}
obtained from $H_{\alpha}=[\alpha\ln(1-\varepsilon)
+\ln(1+(\varepsilon/(1-\varepsilon))^{\alpha})]/(1-\alpha)$, i.e.\
from
$\ln[(1-\varepsilon)^{\alpha}+\varepsilon^{\alpha}]/(1-\alpha)$.

\begin{figure}[t]
\centering
\includegraphics[width=11cm]{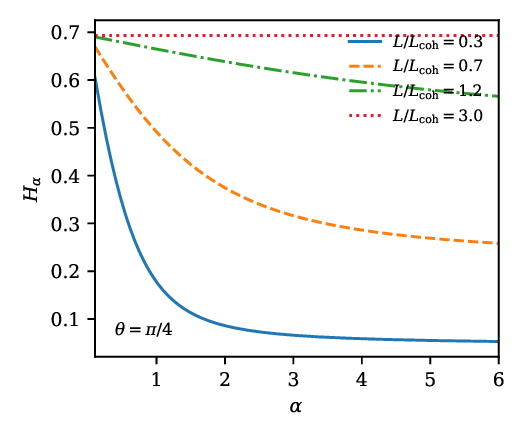}
\caption{$H_{\alpha}$ versus the R\'enyi index at fixed baselines
($\theta=\pi/4$). The monotonic decrease in $\alpha$ is a property
of the R\'enyi family; the physically relevant feature is the
vertical spread between curves, which shrinks as $L/\Lcoh$ grows
and vanishes on the plateau. The vanishing is not an independent
numerical observation: on the plateau $\Xip\to\cos2\theta$ is
$\alpha$-independent, so all indices return the same value $\ln2$
at maximal mixing.}  \label{fig:alpha}
\end{figure}

The leading term is $\varepsilon^{\alpha}/(1-\alpha)$; the
$\alpha\varepsilon$ term is of order $\varepsilon^{1-\alpha}$
relative to it and is \emph{subtracted}, so the approach to the
power law is from \emph{below}. Differentiating
Eq.~\eqref{eq:subexp} term by term (the expansion parameter of the
correction terms is $\varepsilon^{\alpha}$, not $\varepsilon$),
\begin{equation}
\frac{d\ln H_{\alpha}}{d\ln\varepsilon}
=\alpha-\alpha(1-\alpha)\,\varepsilon^{1-\alpha}
-\frac{\alpha}{2}\,\varepsilon^{\alpha}
+\frac{5\alpha}{12}\,\varepsilon^{2\alpha}
+\frac{\alpha}{2}\,\varepsilon
+\mathcal{O}\big(\varepsilon^{1+\alpha},\varepsilon^{3\alpha}\big),
\label{eq:slope}
\end{equation}
so that for $0<\alpha<1$ the slope rises towards $\alpha$ as
$\varepsilon\to0$. At $\varepsilon\simeq10^{-3}$ the first two
terms of Eq.~\eqref{eq:slope} give $0.492$ for $\alpha=0.5$ and
$0.760$ for $\alpha=0.8$, the three-term truncation gives $0.4842$
and $0.7582$, and the exact numerical slopes are $0.4845$ and
$0.7485$.
 For $\alpha>1$,
\begin{equation}
H_{\alpha}\simeq\frac{\alpha}{\alpha-1}\,\varepsilon
=\frac{\alpha}{\alpha-1}\,\frac{s}{2}\Big(\frac{L}{\Lcoh}\Big)^{2},
\label{eq:lin}
\end{equation}
and for $\alpha\to1$, $S_{\rm
vN}\simeq-\varepsilon\ln\varepsilon$. The $\alpha\to1^{+}$ limit
of Eq.~\eqref{eq:lin} is singular ($\alpha/(\alpha-1)\to\infty$),
so Eqs.~\eqref{eq:sub} and~\eqref{eq:lin} are not uniformly valid
across $\alpha=1$; for $\alpha>1$ the logarithmic slope tends to
$1$, not to $\alpha$. Equations~\eqref{eq:sub}--\eqref{eq:lin}
make the role of $\alpha$ quantitative: at fixed (small)
$\varepsilon$ the ratio $H_{0.5}/H_{2}\simeq \varepsilon^{-1/2}$
at leading order grows without bound as $\varepsilon\to0$, so low
indices are parametrically more sensitive to the onset of
separation, at the price of a weaker absolute signal.
Fig.~\ref{fig:alpha} displays this trade-off directly: the
vertical spread of $H_{\alpha}$ across $\alpha\in[0.1,6]$ is
largest at small $L/\Lcoh$, shrinks as the baseline grows, and
vanishes identically on the plateau at maximal mixing, where all
indices give $\ln2$. The index is thus a diagnostic of the
\emph{transient} only; it carries no information about the
asymptotic state, whose entropy is fixed by $\theta$ alone.

\begin{figure}[t]
\centering
\includegraphics[width=15cm]{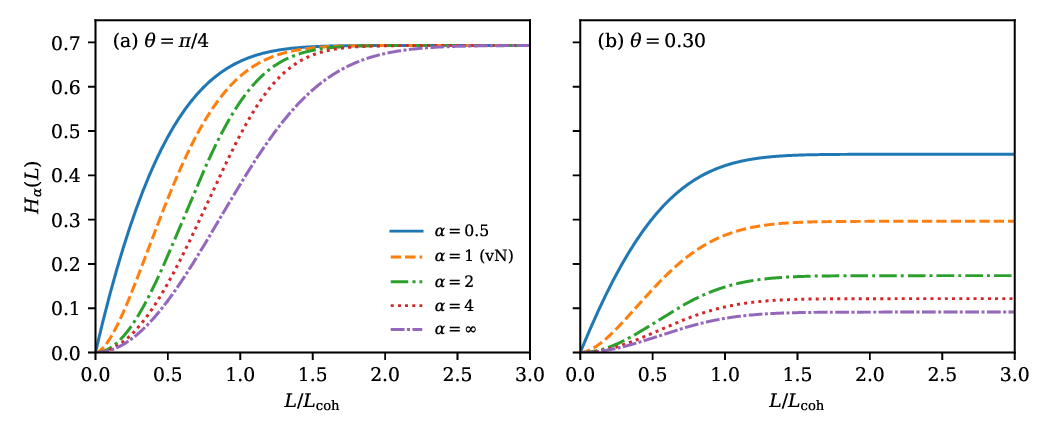}
\caption{Exact R\'enyi entropy, Eq.~\eqref{eq:main}, versus
$L/\Lcoh$ for $\alpha=0.5,1,2,4,\infty$. (a) Maximal mixing
$\theta=\pi/4$: all curves rise monotonically and saturate at
$\ln2$. (b) $\theta=0.30$: the same dynamics but a plateau at
$H_{1}^{(\infty)}=0.296$, $H_{2}^{(\infty)}=0.174$. The ordering
in $\alpha$ is the same as on the plateau ($H_{\alpha}$ decreases
with $\alpha$ at fixed $\Xip$). In panel (b), $\alpha=0.5$ rises
fastest and saturates highest; at maximal mixing in panel (a), the
plateau spread vanishes.} \label{fig:dynamics}
\end{figure}

The approach to the plateau is shown in Fig.~\ref{fig:dynamics}.
Panel (a) is the maximal-mixing case, where all five curves rise
monotonically and converge on $\ln2$; panel (b) is $\theta=0.30$,
where the same dynamics produces the angle-locked plateau. The two
panels illustrate a point that is easy to get wrong: the ordering
of the curves in $\alpha$ is \emph{the same} in the transient and
on the plateau. At $L=0.3\,\Lcoh$ and $\theta=0.30$ one has
$H_{0.5}=0.206$ against $H_{1}=0.071$ and $H_{2}=0.027$, i.e.\ the
smallest index is the largest, exactly as on the plateau where
$H_{0.5}^{(\infty)}=0.448>H_{1}^{(\infty)}=0.296>H_{2}^{(\infty)}=0.174$.
This is a theorem, not an accident: for any spectrum, $\partial
H_{\alpha}/\partial\alpha<0$ identically, so no dynamical
mechanism can invert the $\alpha$ ordering. What does change
between the two regimes is the \emph{spacing} of the curves, not
their order. At small $L/\Lcoh$ the ratios are large
($H_{0.5}/H_{2}\simeq\varepsilon^{-1/2}$ at leading order,
Eq.~\eqref{eq:sub}) because low indices respond to a small
$\lambda_{-}$ with a fractional power, whereas near the plateau
the ratios relax to the $\theta$-dependent values of
Eq.~\eqref{eq:plateau}. A measurement that fixes $\alpha$
therefore samples the same monotone family at different degrees of
compression, and the diagnostic content of $\alpha$ is the
\emph{shape} of the rise, not a reversal of ordering.

\section{Three-flavor extension: a two-riser curve}
\label{sec:threeflavor}
The two-flavor result generalizes without any new ingredient. In the
mass basis
\begin{equation}
(\rho_f)_{ij}=U_{\alpha i}^{*}U_{\alpha j}\,
\Dmp_{ij}(L),\qquad
\Dmp_{ij}=\exp\!\Big[-\Big(\frac{L}{\Lcoh^{ij}}\Big)^{2}\Big],
\label{eq:rho3}
\end{equation}
with $\Dmp_{ii}\equiv1$. Since $\Lcoh^{ij}\propto1/|\Delta m_{ij}^{2}|$,
the three pairs decohere at parametrically different rates. For the
electron flavor and normal ordering with
$\sin^{2}\theta_{12}=0.304$, $\sin^{2}\theta_{13}=0.0222$ one has
$|U_{e1}|^{2}=\cos^{2}\theta_{12}\cos^{2}\theta_{13}=0.6805$,
$|U_{e2}|^{2}=0.297$, $|U_{e3}|^{2}=0.0222$ and
$\Delta m^{2}_{31}/\Delta m^{2}_{21}=33.8$. Measuring the baseline in
units of the \emph{shortest} coherence length,
\begin{equation}
u\equiv\frac{L\,|\Delta m^{2}_{31}|}{4\sqrt{2}E^{2}\sigma_x},
\end{equation}
the three damping factors are
$\Dmp_{31}=e^{-u^{2}}$, $\Dmp_{32}=e^{-u^{2}(1+\epsilon)^{2}}$ with
$\epsilon\equiv\Delta m^{2}_{21}/\Delta m^{2}_{31}=0.0296$, and
$\Dmp_{21}=e^{-(u/33.8)^{2}}$. The $3$--$2$ damping is thus slightly
\emph{faster} than the $3$--$1$ one, $\Dmp_{32}=e^{-1.060\,u^{2}}$;
setting $\Dmp_{32}\simeq e^{-u^{2}}$ is an approximation that
misplaces the first riser by about $3\%$ in $u$ and is used only to
keep the notation compact.

\begin{figure}[t]
\centering
\includegraphics[width=11cm]{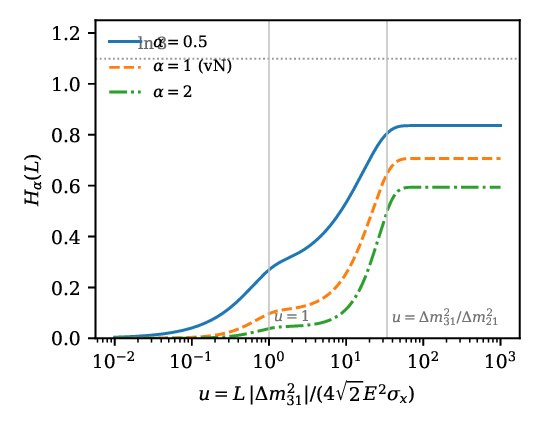}
\caption{Three-flavor two-riser curve: $H_{\alpha}(L)$ for $\nu_e$
versus $u=L|\Delta m^{2}_{31}|/(4\sqrt{2}E^{2}\sigma_x)$. Vertical
lines mark $u=1$ and $u=\Delta m^{2}_{31}/\Delta m^{2}_{21}=33.8$.
The first riser corresponds to the death of the coherences
involving $\nu_3$, the second to the death of the $1$--$2$
coherence. The intermediate shoulder is an inflection, not a
plateau, because the $1$--$2$ coherence is already decaying there.
The upper asymptote is $H_{1}=0.707$, $H_{2}=0.594$, well below
$\ln3=1.099$ (dotted).} \label{fig:threeflavor}
\end{figure}

Two structures therefore appear. For $u\gtrsim3$ the $1$--$3$ and
$2$--$3$ coherences are dead while the $1$--$2$ coherence is still
largely intact, so the state is an incoherent mixture of $\nu_3$ with
a coherent $(\nu_1,\nu_2)$ block. In the idealised limit
$\Dmp_{21}\to1$, the block-diagonal effective subsystem has
eigenvalues $\{0.9778,\,0.0222,\,0\}$ and entropy $H_{1}=0.107$
(and $H_{2}=0.044$, $H_{0.5}=0.258$, $H_{\infty}=0.022$);
these are not raw flavor probabilities. This limit describes the
adiabatic, matter-free subsystem after the $\nu_3$ coherences have
decayed while the $1$--$2$ coherence remains intact; in the real
dynamics $\Dmp_{21}$ has already begun to fall, and the resulting
\emph{shoulder} is a genuine inflection rather than a true plateau.
The slope $dH_{1}/d\ln u$ drops from $0.054$ at $u=1$ to a minimum of
$0.017$ at $u\simeq1.74$ and then rises again to $0.037$ at $u=3$ and
$0.083$ at $u=5$. The minimum is a genuine inflection point, not a
near-plateau: $d^{2}H_{1}/du^{2}$ changes sign there, and the
vanishing of $dH_{1}/d\ln u$ is prevented only by the residual decay
of $\Dmp_{21}$. The shoulder sits at
$H_{1}=0.115$, $H_{2}=0.046$, $H_{0.5}=0.313$, i.e.\ about $8\%$
above the idealised value, and the riser is only half complete at
$u\simeq0.55$ ($H_{1}=0.057$). At $u\simeq33.8$ the
$1$--$2$ coherence is half dead and the second riser is under way;
it is complete only for $u\gtrsim3\times33.8$, where the spectrum
collapses to the populations $\{0.6805,0.297,0.0222\}$, giving
$H_{1}=0.707$, $H_{2}=0.594$, $H_{0.5}=0.836$, i.e.\ the purity
$\mathcal{P}=\sum_i|U_{ei}|^{4}=0.552$ and
$H_{2}^{(\infty)}=-\ln0.552=0.594$. The absolute ceiling
$\ln3=1.099$ is approached only in the unphysical limit in which all
three populations equalize. The full curve is shown in
Fig.~\ref{fig:threeflavor}; the intermediate values
$H_{1}(u=10)=0.255$ and $H_{1}(u=33.8)=0.646$ quantify the second
riser, whose steepest point is at $u\simeq21.5$.

Two remarks are in order. First, the two-step structure is a
three-flavor effect with no two-flavor analogue, and its risers are
located at fixed, known values of $u$; it is therefore a sharper
kinematic fingerprint than a single plateau. Second, the ordering of
the risers is set by the mass hierarchy: for inverted ordering the
roles of $\nu_3$ and the $(\nu_1,\nu_2)$ pair in the first step are
interchanged, but the second riser stays at
$u\simeq|\Delta m^{2}_{31}|/\Delta m^{2}_{21}$, so the position of
the second riser is hierarchy independent while the first is not.

\section{What the plateau height measures}
\label{sec:compare}
The comparison we want to make is not between ``kinematic'' and
``environmental'' physics, and---we must be explicit about
this---it is not a comparison between two \emph{dephasing bases}
either. The R\'enyi entropy is a spectral function,
$H_{\alpha}=H_{\alpha}(\{\lambda_k\})$, and is therefore invariant
under unitary changes of basis. Two density matrices with the same
spectrum have the same entropy no matter which basis the
coherences were lost in. A statement of the form ``the plateau
height tells us in which basis the decoherence acts'' is
consequently not tenable as it stands, and we do not make it. What
the plateau height does measure is the asymptotic \emph{spectrum},
and therefore the asymptotic \emph{populations} of $\rho_f$ in the
mass basis.

This distinction is the whole content of the section, so it is worth
spelling out with the two channels that are usually contrasted.

\emph{(a) Pure dephasing.} A channel that suppresses the
off-diagonal elements of $\rho_f$ in some basis $B$ while leaving the
diagonal (the $B$-populations) untouched has the asymptotic state
$\rho_f^{(\infty)}=\mathrm{diag}_B(\rho_f(0))$. Its spectrum is the
set of $B$-populations of the initial state. For the initial state
$|\nu_\alpha\rangle$ the $B$-populations are
$p_i=|U_{\alpha i}|^{2}$ if $B$ is the mass basis, and
$p_\beta=\delta_{\alpha\beta}$ if $B$ is the flavor basis. The two
cases therefore give
\begin{equation}
B=\text{mass}:\ \ \rho_f^{(\infty)}=\mathrm{diag}(\cos^{2}\theta,
\sin^{2}\theta),\quad H_{\alpha}=H_{\alpha}(|\cos2\theta|),
\label{eq:attM}
\end{equation}
\begin{equation}
B=\text{flavor}:\ \ \rho_f^{(\infty)}=\mathrm{diag}(1,0),\quad
H_{\alpha}=0 .
\label{eq:attF}
\end{equation}
Flavor-basis dephasing of a state produced as a flavor eigenstate is
thus entropically \emph{trivial}: it does not produce $\ln2$, it
produces zero. This is the point on which the earlier framing of
this paper was wrong, and Eq.~\eqref{eq:attF} replaces the claim that
flavor dephasing leads to the maximally mixed state.

\emph{(b) Depolarization.} The only channel that yields
$\rho_f^{(\infty)}=\mathbb{1}/2$, and hence $H_{\alpha}=\ln2$ for
every $\alpha$ and every $\theta$, is one that equalizes the
populations as well as killing the coherences. Complete
depolarization, $\rho_f\mapsto(1-p)\rho_f+p\,\mathbb{1}/2$ with
$p\to1$, is the canonical example; a thermalizing or strongly
scrambling environment does the same. Such a channel is not
equivalent to dephasing in any basis, and in particular it is not
what a flavor-diagonal Markovian environment does to a flavor
eigenstate.

The correct statement of the discriminator is therefore the
following. A plateau at the angle-locked value
Eq.~\eqref{eq:plateau} signals that the mass-basis populations
$|U_{\alpha i}|^{2}$ have been \emph{preserved} while the coherences
died; this is what envelope separation does, since the group
velocities and dispersion relations are those of the mass
eigenstates, and it is also what any other pure-dephasing channel in
the mass basis would do. A plateau pinned at $\ln2$ for a channel
with $\theta\neq\pi/4$ signals that the populations have been
\emph{equilibrated}, i.e.\ that the dynamics is depolarizing rather
than purely dephasing. A plateau at zero signals that the coherences
died in a basis in which the initial state is diagonal, which for a
flavor eigenstate means the flavor basis. The three end points
$H_{\alpha}(|\cos2\theta|)$, $\ln2$ and $0$ thus classify the
\emph{channel type}---population-preserving, population-equalizing,
or trivially dephasing---and only in the first case does the height
carry information about the mixing angle.

\begin{figure}[t]
\centering
\includegraphics[width=11cm]{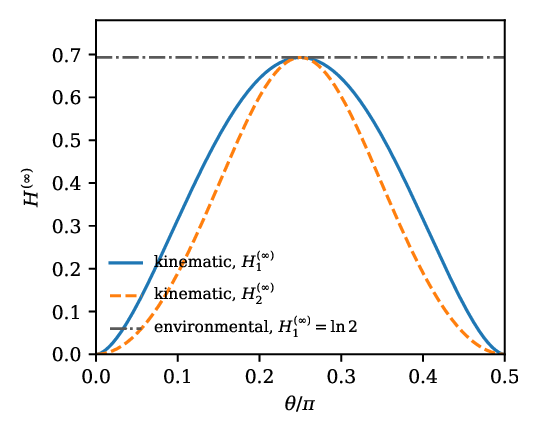}
\caption{Asymptotic entropy versus mixing angle.
Population-preserving (pure) dephasing in the mass basis (solid,
dashed) gives the angle-locked plateau of Eq.~\eqref{eq:plateau};
complete depolarization (dash-dotted) gives $\ln2$ for all
$\theta$; trivial dephasing in a basis where the initial state is
diagonal (dotted, at zero) gives $H_{\alpha}=0$. The height of the
plateau therefore classifies the channel type---population
preserving, population equalizing, or trivially dephasing---rather
than identifying a dephasing basis, since the entropy is basis
invariant.} \label{fig:compare}
\end{figure}

This is illustrated in Fig.~\ref{fig:compare}, where the
angle-locked curve is plotted against $\theta$ over the full range
together with the two $\theta$-independent reference values $\ln2$
and $0$. The vertical gap between the angle-locked curve and $\ln2$
is $\ln2-H_{1}^{(\infty)}=0.397$ (exact) at $\theta=0.30$ and $0.637$ at
$\theta=0.10$; it vanishes quadratically as $\theta\to\pi/4$, since
$H_{1}^{(\infty)}=\ln2-\tfrac12\cos^{2}2\theta-\tfrac1{12}\cos^{4}2\theta+\mathcal{O}(\cos^{6}2\theta)$
there, and the $\alpha=2$ curve behaves the same way with a larger
amplitude,
\begin{equation}
\ln2-H_{2}^{(\infty)}=\ln\!\left(1+\cos^{2}2\theta\right)
=\cos^{2}2\theta-\tfrac12\cos^{4}2\theta+\mathcal{O}(\cos^{6}2\theta),
\label{eq:gap2}
\end{equation}
which is $0.519$ at $\theta=0.30$; the truncated two-term series
gives $0.449$ there, so the closed form is the safe one to quote.
For general $\alpha$ no comparably compact closed form exists, and
Eq.~\eqref{eq:plateau} is evaluated numerically. The gap to zero,
$H_{1}^{(\infty)}$, is largest at maximal mixing. Both mass-basis
curves fall monotonically from $\ln2$ at $\theta=\pi/4$ to $0$ at
$\theta=0$, so a measured plateau height maps one-to-one onto
$|\cos2\theta|$ and hence onto the mixing angle---\emph{provided} the
channel is known to be population preserving. Absent that
assumption, a measured height constrains the pair (channel type,
mixing angle) rather than the mixing angle alone, and the
degeneracy can only be broken by an independent handle on the
channel, for instance the absence of a shift in the total event rate
that a depolarizing component would induce.

Two further caveats must be stated. (i) In matter, coherent forward
scattering replaces $\theta$ by a density-dependent $\theta_m$, and
the damping factors $\Dmp_{ij}$ must be referred to the
\emph{propagation} eigenstates rather than to the vacuum mass
eigenstates. The structure of Eq.~\eqref{eq:plateau} survives, but the
angle that enters it is the matter angle at the point where the
coherent superposition is prepared, $\theta_m(L_{\rm prod})$, not the
vacuum angle and not $\theta_m$ at the detector: the initial flavor
state decomposes over the propagation eigenstates with amplitudes
$\cos\theta_m$ and $\sin\theta_m$ at production, and it is these
populations that decoherence preserves. For constant density the
substitution $\theta\to\theta_m$ is exact; for the adiabatic,
slowly varying solar profile the same replacement holds with
$\theta_m$ evaluated at production, and the entropy is frozen once the
coherences have died. Equation~\eqref{eq:plateau} is therefore not
directly applicable to solar $^{8}$B neutrinos without this
replacement, and the estimates below are a kinematic baseline rather
than a substitute for a full adiabatic MSW treatment. (ii) The
identification of the plateau requires $L\gg\Lcoh$ for the relevant
pair, which, as Sec.~\ref{sec:scales} shows, is satisfied for solar
but not for terrestrial baselines at realistic widths.

\section{Numerical scales}
\label{sec:scales}
Table~\ref{tab:scales} collects $\Lcoh$ from Eq.~\eqref{eq:Lcoh} for
representative regimes, together with the ratio $L/\Lcoh$ that decides
whether the plateau is reached. Two comments are necessary.

First, the values differ by factors of a few from those quoted in an
earlier version of this analysis; the discrepancy was traced to an
inconsistent width convention (an effective $\sigma_x\simeq0.5$\,nm
having been used while the table was labelled $0.1$\,nm). The numbers
below follow Eq.~\eqref{eq:Lcoh} with the convention of
Appendix~\ref{app:conv}, and the prefactor $4\sqrt2$ has been checked
against the direct Gaussian overlap integral.

Second, and more importantly, for T2K, DUNE and JUNO the ratio
$L/\Lcoh$ is of order $10^{-6}$--$10^{-3}$ for
$\sigma_x=0.1$--$10\,\mathrm{nm}$. Kinematic decoherence is therefore
\emph{completely negligible} in these configurations, and the
angle-locked plateau is not accessible there. For solar neutrinos the
situation is marginal rather than asymptotic: with
$\sigma_x=0.1\,\mathrm{nm}$ one has $L/\Lcoh\simeq2\times10^{2}$,
but with $\sigma_x=10\,\mathrm{nm}$ the ratio falls to $\simeq2$, so
that the plateau is only half approached. The asymptotic regime is
thus reached for solar neutrinos only for the narrower end of the
plausible width range, and for no terrestrial configuration at all.
This is a physically important negative result: the entropic
signature proposed here is at best a solar (and, in principle,
astrophysical) probe, not an accelerator one, unless the effective
packet width is orders of magnitude larger than the values assumed
here. We state it explicitly rather than presenting the plateau as a
generic long-baseline prediction. This kinematic-decoherence treatment should be read as a baseline
framework, and as an upper-bound estimate of the kinematic contribution,
not a complete solar propagation model: real solar $^{8}\text{B}$
neutrinos are additionally subject to adiabatic MSW matter effects in
the solar interior.

\begin{table*}[t]
\centering
\caption{Coherence lengths from Eq.~\eqref{eq:Lcoh} with
$\sigma_x=0.1$ and $10\,\mathrm{nm}$ (rms convention of
Appendix~\ref{app:conv}), and the corresponding ratios $L/\Lcoh$.
The two width columns are given separately because the ratio scales
linearly in $\sigma_x$; the last two columns are therefore not
independent. $|\Delta m^{2}|$ is the pair that dominates the
oscillation at the stated energy: $\Delta m^{2}_{31}$ for T2K and
DUNE, $\Delta m^{2}_{21}$ for JUNO and for the solar $^{8}$B
survival channel.}
\label{tab:scales}
\small
\begin{ruledtabular}
\begin{tabular}{lccccccc}
Regime & $L$ [km] & $\langle E\rangle$ & $|\Delta m^{2}|$ [eV$^{2}$]
& $\Lcoh(0.1\,{\rm nm})$ [km] & $\Lcoh(10\,{\rm nm})$ [km]
& $\frac{L}{\Lcoh}(0.1\,{\rm nm})$ & $\frac{L}{\Lcoh}(10\,{\rm nm})$\\
\hline
T2K & $295$ & $0.6$ GeV & $2.5\times10^{-3}$ & $8.1\times10^{7}$ & $8.1\times10^{9}$ & $3.6\times10^{-6}$ & $3.6\times10^{-8}$\\
DUNE & $1300$ & $2.5$ GeV & $2.5\times10^{-3}$ & $1.4\times10^{9}$ & $1.4\times10^{11}$ & $9.2\times10^{-7}$ & $9.2\times10^{-9}$\\
JUNO & $53$ & $3$ MeV & $7.5\times10^{-5}$ & $6.8\times10^{4}$ & $6.8\times10^{6}$ & $7.8\times10^{-4}$ & $7.8\times10^{-6}$\\
Solar $^{8}$B & $1.5\times10^{8}$ & $10$ MeV & $7.5\times10^{-5}$ & $7.5\times10^{5}$ & $7.5\times10^{7}$ & $2.0\times10^{2}$ & $2.0$\\
\end{tabular}
\end{ruledtabular}
\end{table*}

\section{Relation to previous work}
\label{sec:previous}
Entropy-based diagnostics of neutrino decoherence are not new, and it
is worth being precise about what is added here.

(i) \emph{Wave-packet decoherence and coherence lengths.} The damping
factor $\Dmp(L)$ and the coherence length are standard
\cite{Kayser1981,GiuntiKim2007,Beuthe2003,Nussinov2000,
AkhmedovSmirnov2009,Naumov2010}; the general treatment of
oscillations as a quantum-mechanical damping phenomenon, including
the density-matrix formulation we use, goes back to
Refs.~\cite{Stodolsky1987,Stodolsky1988,BenattiFloreanini}. Our
Eq.~\eqref{eq:Gaussian} is the usual Gaussian overlap; the only
novelty in this respect is the explicit bookkeeping of conventions in
Appendix~\ref{app:conv}, which is what resolves the numerical
discrepancy of earlier versions.

(ii) \emph{Entanglement and entropy in oscillations.} The literature
on entanglement in neutrino oscillations
\cite{Blasone2015,Capolupo2019} works mostly in the flavor basis and
asks how much entanglement between flavor modes is generated by
mixing. Our object is different: we consider the single-neutrino
reduced state after tracing the \emph{spatial} degree of freedom, and
we ask how its mixedness evolves. The two questions are related but
not identical, and the plateau structure we find is a property of the
latter.

(iii) \emph{von Neumann entropy of the reduced state.} The closest
antecedent is Ref.~\cite{MitaniOda2023}, which studies the entropy of
the WP-reduced density matrix of a propagating neutrino and its
decoherence. For two flavors and Gaussian packets the spectrum of
that state is $\lambda_{\pm}=(1\pm\Xip)/2$ with the $\Xip(L)$ of
Eq.~\eqref{eq:Xi}, so the von Neumann entropy is
\begin{equation}
S_{\rm vN}(L)=-\frac{1+\Xip}{2}\ln\frac{1+\Xip}{2}
-\frac{1-\Xip}{2}\ln\frac{1-\Xip}{2},
\label{eq:mitani}
\end{equation}
which is exactly the $\alpha\to1$ limit of Eq.~\eqref{eq:Halpha}.
Our Eq.~\eqref{eq:main} at $\alpha=1$ therefore reproduces that
result, and we do not claim it as new. The genuinely new content is
(a) the closed form for arbitrary $\alpha$ and the resulting
$\alpha$-dependent short-distance scaling
Eqs.~\eqref{eq:sub}--\eqref{eq:lin}, which shows that the family
$H_{\alpha}$ is a one-parameter spectral filter on a single
decoherence variable; (b) the identification of the plateau as angle
locked and its use as a diagnostic of the decoherence channel
(population preserving vs.\ equalizing), including the explicit
statement of what the height cannot discriminate; and (c) the
three-flavor two-riser curve of Sec.~\ref{sec:threeflavor}. Points
(a)--(c) are refinements of the same reduced-state construction, not
a different physical mechanism, and the paper should be read
accordingly. For the relation between the quantum-mechanical and
quantum-field-theoretic treatments of oscillation coherence, which
sets the domain of validity of the WP description used here, see
Ref.~\cite{Akhmedov2022}.

(iv) \emph{R\'enyi entropy in open quantum systems.} The use of
$H_{\alpha}$ as a spectral filter is standard
\cite{Renyi1961,Zyczkowski2003}; what is specific here is that the
two-flavor spectrum depends on a single decoherence variable, which
makes the family exactly solvable and the $\alpha$-dependence
transparent.

We also correct two statements that appeared in earlier drafts and
that we could not substantiate: the relation
$\mathcal{P}=1-2P_{12}(1-P_{12})$ between purity and transition
probability, which does not hold in general and is replaced by the
exact identity Eq.~\eqref{eq:purityloss}; and the claim that
$H_{2}$ can be obtained from data without any tomographic input,
which is too strong, since $\mathcal{P}$ requires the coherences.

\section{Conclusions}
\label{sec:conclusions}
We have shown that the R\'enyi entropy of the WP-reduced flavor state
of a propagating neutrino is exactly solvable, Eq.~\eqref{eq:main},
and that its asymptotic value is fixed by the mixing angle,
Eq.~\eqref{eq:plateau}. Because $H_{\alpha}$ depends only on the
spectrum of $\rho_f$, the angle-locked value does not identify the
basis in which the coherences were lost; it records that the
mass-basis populations $|U_{\alpha i}|^{2}$ survived the decoherence.
The end point therefore classifies the channel---population
preserving (angle-locked), population equalizing (depolarizing,
$\ln2$), or trivially dephasing ($0$)---and it does so through the
end point rather than the rate, which is model dependent and
degenerate with the packet width. It is
important to be precise about the scope of this statement: the
height of the plateau is insensitive to the packet width \emph{only
in the asymptotic regime}, where the width has already done its work
and only the diagonal of $\rho_f$ survives; the \emph{approach} to
the plateau, and in particular the baseline at which it is reached,
scales as $\Lcoh\propto\sigma_x$ and is therefore strongly
width dependent. In three flavors the plateau
becomes a two-riser curve, with an inflection near $u\simeq1.7$ and a
second riser at $u\simeq\Delta m^{2}_{31}/\Delta m^{2}_{21}$; the
intermediate feature is a shoulder, not a flat plateau, because the
$1$--$2$ coherence has already begun to decay when the coherences
involving $\nu_3$ die.

The main limitation is quantitative: at realistic packet widths the
ratio $L/\Lcoh$ is tiny for accelerator and reactor baselines, so the
effect is a solar-neutrino signature, and even there the asymptotic
regime requires $\sigma_x$ at the low end of the plausible range.
Moreover, the entropy itself is not an observable: it must be
reconstructed from the coherences of $\rho_f$, which in practice
means flavor tomography or a global fit to the survival probability.
Turning this into a measurement
requires an independent handle on the effective packet width---without
which $\Lcoh$, and hence the baseline at which the plateau is
reached, is not predicted---together with a tomographic or global-fit
extraction of the coherences of $\rho_f$; both lie beyond the scope
of the present paper and are left for future work. We make no claim
about the precision attainable in such an analysis. Extensions to matter effects with a
position-dependent $\theta_m$, to non-Gaussian envelopes, and to
non-standard decoherence channels with a different attractor are
natural.

\begin{acknowledgments}
The author thanks the Research Office of the Qazvin Branch, Islamic
Azad University, for support.
\end{acknowledgments}

\appendix
\section{Spatial rate of entropy production}
\label{app:rate}
From Eq.~\eqref{eq:main} and the chain rule,
\begin{equation}
\frac{dH_{\alpha}}{dL}=
\frac{\partial H_{\alpha}}{\partial\Xip}
\frac{\partial\Xip}{\partial\Dmp}
\frac{\partial\Dmp}{\partial L},
\end{equation}
with
\begin{align}
\frac{\partial\Xip}{\partial\Dmp}&=
\frac{\sin^{2}2\theta\,\Dmp}{\Xip},\\
\frac{\partial\Dmp}{\partial L}&=-\frac{2L}{\Lcoh^{2}}\,\Dmp,\\
\frac{\partial H_{\alpha}}{\partial\Xip}&=
\frac{\alpha}{2(1-\alpha)}\,
\frac{\big(\frac{1+\Xip}{2}\big)^{\alpha-1}
-\big(\frac{1-\Xip}{2}\big)^{\alpha-1}}
{\big(\frac{1+\Xip}{2}\big)^{\alpha}
+\big(\frac{1-\Xip}{2}\big)^{\alpha}} .
\end{align}
Since $\Xip\le1$, the last factor is strictly negative for all
$\alpha>0$ (it equals $-1$ at $\alpha=2$ and $-1/(1+\Xip)$ as
$\alpha\to\infty$), while $\partial\Xip/\partial\Dmp\ge0$ and
$\partial\Dmp/\partial L\le0$. Hence $dH_{\alpha}/dL\ge0$, and the
inequality is strict for every $L>0$: the only zero of the rate is at
$L=0$, where $\partial\Dmp/\partial L$ vanishes, and the rate
decreases to zero asymptotically as $\Dmp\to0$. Entropy production is
thus monotonic and nowhere flat, which is the precise sense in which
the plateau is an asymptotic statement rather than a stationary
point. For $\alpha=2$,
\begin{equation}
\frac{dH_{2}}{dL}=
\frac{4L}{\Lcoh^{2}}\,
\frac{\sin^{2}2\theta\,\Dmp^{2}}
{1+\cos^{2}2\theta+\sin^{2}2\theta\,\Dmp^{2}} .
\end{equation}
The rate peaks at $L\simeq0.53\,\Lcoh$ (the exact location drifts
from $0.50\,\Lcoh$ at $\theta=0.1$ to $0.61\,\Lcoh$ at maximal
mixing) and tends to zero both at the origin and on the plateau,
which is the quantitative statement that the transition region is
the informative one. Note that the rate is not integrable to a finite
asymptotic value in a finite time: $H_{2}$ approaches its limit only
as $\Dmp^{2}\to0$, i.e.\ exponentially in $(L/\Lcoh)^{2}$.

\section{Width conventions and the localization factor}
\label{app:conv}
Let the envelope be Gaussian with probability density of rms width
$\sigma_{\rm rms}$,
\begin{equation}
|\psi_i(x)|^{2}=\frac{1}{\sqrt{2\pi}\sigma_{\rm rms}}
\exp\!\Big[-\frac{(x-x_i)^{2}}{2\sigma_{\rm rms}^{2}}\Big].
\end{equation}
The overlap of two such densities displaced by $d$ is
$\exp[-d^{2}/(4\sigma_{\rm rms}^{2})]$. With
$d=v_g^{\rm rel}L\simeq(\Delta m^{2}/2E^{2})L$ this gives
$\Dmp=\exp[-(L/\Lcoh)^{2}]$ with
\begin{equation}
\Lcoh=\frac{2E^{2}\sigma_{\rm rms}}{|\Delta m^{2}|}.
\end{equation}
Equation~\eqref{eq:Lcoh} of the main text corresponds to the
alternative variable $\sigma_x=\sigma_{\rm rms}/(2\sqrt2)$, i.e.\
$\sigma_{\rm rms}=2\sqrt2\,\sigma_x$, which is the convention in which
the amplitude is $\propto\exp[-x^{2}/(4\sigma_x^{2})]$. Here $\sigma_x$ consistently denotes the amplitude-width parameter,
not the probability-density rms width. Both conventions are equivalent;
only the numerical prefactor changes, and the values in
Table~\ref{tab:scales} refer to Eq.~\eqref{eq:Lcoh} with
$\sigma_x$ as defined here. A useful cross-check is that the
$4\sqrt2$ prefactor with $\sigma_x=1/(2\sigma_p)$ coincides with the
$2\sqrt2$ prefactor quoted for rms widths in
Ref.~\cite{GiuntiKim2007}.

The localization (kinematic) factor in Eq.~\eqref{eq:Gaussian} is
\begin{equation}
2\pi^{2}\Big(\frac{\sigma_x}{\Losc}\Big)^{2},
\end{equation}
and it is worth recording where the $2\pi^{2}$ comes from, since it
is often quoted without derivation. The envelope of width $\sigma_x$
implies a momentum spread $\sigma_p=1/(2\sigma_x)$; the two mass
eigenstates are emitted with momenta differing by
$\delta p\simeq\Delta m^{2}/(2E)$, and the overlap of their momentum
amplitudes is $\exp[-\delta p^{2}/(8\sigma_p^{2})]$. Using
$\Losc=4\pi E/\Delta m^{2}$, i.e.\ $\delta p=2\pi/\Losc$, this is
$\exp[-\pi^{2}/(2\sigma_p^{2}\Losc^{2})]=
\exp[-2\pi^{2}\sigma_x^{2}/\Losc^{2}]$, which is the quoted factor.
For $\sigma_x=0.1$--$10$\,nm and the oscillation lengths of
Table~\ref{tab:scales} ($\Losc=99.2$\,km for JUNO,
$2.48\times10^{3}$\,km for DUNE, $595$\,km for T2K) the exponent
$2\pi^{2}(\sigma_x/\Losc)^{2}$ lies between $8.2\times10^{-13}$ and
$5.2\times10^{-6}$, so the factor itself lies between
$1-5.2\times10^{-6}=0.9999948$ and $1-8.2\times10^{-13}$. It is
therefore irrelevant at
realistic widths, and we have set it to unity throughout; it would
become important only for widths many orders of magnitude larger, as
in some cosmological or astrophysical production scenarios, or for
$\sigma_x\gtrsim\Losc/(2\pi^{2})^{1/2}\simeq0.2\,\Losc$.



\begin{thebibliography}{99}

\bibitem{Pontecorvo1968}
B.~Pontecorvo, Sov.\ Phys.\ JETP \textbf{26}, 984 (1968)
[Zh.\ Eksp.\ Teor.\ Fiz.\ \textbf{53}, 1717 (1967)].

\bibitem{Maki1962}
Z.~Maki, M.~Nakagawa, and S.~Sakata, Prog.\ Theor.\ Phys.\ \textbf{28},
870 (1962).

\bibitem{Kayser1981}
B.~Kayser, Phys.\ Rev.\ D \textbf{24}, 110 (1981).

\bibitem{GiuntiKim2007}
C.~Giunti and C.~W.~Kim, \emph{Fundamentals of Neutrino Physics and
Astrophysics} (Oxford University Press, Oxford, 2007), Ch.~8.

\bibitem{Beuthe2003}
M.~Beuthe, Phys.\ Rept.\ \textbf{375}, 105 (2003).

\bibitem{Nussinov2000}
S.~Nussinov, Phys.\ Lett.\ B \textbf{477}, 374 (2000).

\bibitem{AkhmedovSmirnov2009}
E.~K.~Akhmedov and A.~Yu.~Smirnov, Phys.\ At.\ Nucl.\ \textbf{72},
1363 (2009).

\bibitem{Naumov2010}
D.~V.~Naumov, Phys.\ Part.\ Nucl.\ Lett.\ \textbf{3}, 129 (2006);
Phys.\ Part.\ Nucl.\ \textbf{73}, 1092 (2010).

\bibitem{Blasone2015}
M.~Blasone, F.~Dell'Anno, S.~De~Siena, and F.~Illuminati, EPL
\textbf{112}, 20005 (2015).

\bibitem{Capolupo2019}
A.~Capolupo, S.~M.~Giampaolo, and G.~Vitiello, Phys.\ Lett.\ B
\textbf{792}, 298 (2019).

\bibitem{MitaniOda2023}
H.~Mitani and K.~Oda, ``Entropy of the neutrino reduced density
matrix and decoherence in wave-packet propagation,''
arXiv:2307.12230 [hep-ph], Phys.\ Lett.\ B \textbf{2023} (in press).

\bibitem{Stodolsky1987}
L.~Stodolsky, Phys.\ Rev.\ D \textbf{36}, 2273 (1987).

\bibitem{Stodolsky1988}
L.~Stodolsky, Gen.\ Rel.\ Grav.\ \textbf{20}, 391 (1988).

\bibitem{Akhmedov2022}
E.~K.~Akhmedov, ``Neutrino oscillations in quantum mechanics and
quantum field theory,'' JHEP \textbf{11} (2022) 082,
arXiv:2208.03736.

\bibitem{BenattiFloreanini}
F.~Benatti and R.~Floreanini, J.\ Phys.\ A \textbf{32}, 2587 (1999);
Phys.\ Rev.\ D \textbf{64}, 085015 (2001).

\bibitem{Renyi1961}
A.~R\'enyi, in \emph{Proceedings of the Fourth Berkeley Symposium on
Mathematical Statistics and Probability} (University of California
Press, Berkeley, 1961), Vol.~1, pp.~547--561.

\bibitem{Zyczkowski2003}
K.~\.Zyczkowski, Open Syst.\ Inf.\ Dyn.\ \textbf{10}, 297 (2003).

\end{thebibliography}
\end{document}